\pdfoutput=1
\documentclass[10pt,twocolumn]{article}

\usepackage[utf8]{inputenc}
\usepackage[T1]{fontenc}
\usepackage{mathptmx}
\usepackage[top=0.55in,bottom=0.58in,left=0.54in,right=0.54in,columnsep=0.22in]{geometry}
\usepackage{amsmath,amssymb}
\usepackage{array}
\usepackage{graphicx}
\usepackage{booktabs}
\usepackage{tabularx}
\usepackage{cite}
\usepackage{url}
\usepackage[font=small,labelfont=bf]{caption}
\usepackage{titlesec}
\usepackage{microtype}
\usepackage{flushend}
\newcolumntype{L}{>{\raggedright\arraybackslash}X}

\titleformat{\section}{\normalfont\normalsize\bfseries}{\thesection.}{0.5em}{}
\titleformat{\subsection}{\normalfont\small\bfseries}{\thesubsection}{0.5em}{}
\titlespacing*{\section}{0pt}{6.5pt plus 2pt minus 1pt}{2.5pt plus 1pt}
\titlespacing*{\subsection}{0pt}{5.0pt plus 1pt minus 1pt}{1.8pt plus 1pt}

\begin{document}

\twocolumn[{
\begin{@twocolumnfalse}
\begin{center}
{\Large\bfseries Paired \texttt{int8} Secure Aggregation for Blockchain-Auditable BLE Federated Learning}\\[5pt]
{\normalsize Md Newaz Alam\textsuperscript{1}, Jing Huey Khor\textsuperscript{1,*}, Nicholas Cheah Yet P'ng\textsuperscript{2}, Siow Yong Low\textsuperscript{1}, and Michail Sidorov\textsuperscript{3}}\\[3pt]
{\footnotesize \textsuperscript{1}Connected Intelligence Research Group, University of Southampton Malaysia, Iskandar Puteri 79200, Johor, Malaysia}\\
{\footnotesize \textsuperscript{2}School of Electronics and Computer Science, University of Southampton, Southampton SO17 1BJ, United Kingdom}\\
{\footnotesize \textsuperscript{3}School of Advanced Technology, Xi'an Jiaotong-Liverpool University, Suzhou 215123, China}\\
{\footnotesize *Correspondence: \texttt{j.khor@soton.ac.uk}}
\end{center}
\vspace{2pt}
\noindent\textbf{Abstract}---Combining update confidentiality with public-ledger provenance in TinyML federated learning (FL) over Bluetooth Low Energy (BLE) sensors creates tight memory, bandwidth, and protocol trade-offs. Existing blockchain-FL systems either expose plaintext updates or assume Linux-class nodes with direct ledger access, while multi-round secure aggregation (SecAgg) adds interactive recovery rounds and bit-width expansion that strain 256~KB SRAM microcontrollers. Meanwhile, offline Ethereum signing over lossy BLE links risks nonce deadlock and conflicts with plaintext on-chain commitments once weights are masked. We present \emph{Paired Epoch-Keyed \texttt{int8} Secure Aggregation} with three-stage server validation and bounded nonce recovery. An even number of clients ($N=2P$) reuse \texttt{secp256k1} keys for one-time wallet-bound ECDH pairing and apply counter-mode Keccak-256 masks on stack to $[-64,63]$-clipped local deltas modulo 256. Each update is hidden up to its 2-client pair sum while keeping the exact 12,912-byte \texttt{int8} payload and zero extra BLE round-trips at +204~B static SRAM (+2,024~B Flash) in ARM Cortex-M4F builds. In live 4-client C++17 HTTP integration and norm tests, ECDSA commitment checks, complete-pair gating without unmasking, and a calibrated $L_2$-norm filter ($\tau_{\mathrm{pair}}=500$) achieve 100\% detection of epoch desync and 10\%/full saturating poisoning at 0\% false positives across standard and high-rate early updates. ProVerif~2.05 verifies all 14 symbolic security queries in 0.40~s.

\vspace{3.5pt}
\noindent\textbf{Keywords:} Blockchain, Federated Learning, Secure Aggregation, BLE Sensor Networks, Offline Ethereum Signing, TinyML.
\vspace{5pt}
\end{@twocolumnfalse}
}]

\section{Introduction}
\label{sec:intro}

Federated Learning (FL) enables battery-powered TinyML sensor nodes---running Mbed~OS on ARM Cortex-M4F microcontrollers (256~KB SRAM, 1~MB Flash) over Bluetooth Low Energy (BLE) for occupancy sensing, wearable monitoring, and industrial telemetry---to train collaborative models without uploading raw sensor streams~\cite{mcmahan2017communication,tinyfedtl2022,tinyfl2023}. Decentralized deployments, however, often demand two properties that conflict sharply under microcontroller RAM and radio budgets: \emph{update confidentiality}, limiting what honest-but-curious edge gateways and aggregation servers can infer from individual client updates, and \emph{cryptographic provenance}, anchoring submitted parameter updates to authorized client identities on a public ledger~\cite{nguyen2021flblockchain,cai2025tbdata}.

Current architectures leave an engineering gap at the RAM-constrained BLE microcontroller boundary for three reasons. First, recent blockchain-FL frameworks either run on gigabyte-class Linux platforms (e.g., Raspberry Pi in TinyFLChain~\cite{tinyflchain2025} and 8~GB nodes in TITAN-FedAnil+~\cite{hadi2026titan}) or depend on permissioned Hyperledger gateways~\cite{rimoli2024bcca,bedash2026access} with continuous IP/RPC connectivity, rather than non-IP BLE sensor nodes signing public-chain transactions offline. Second, classical Secure Aggregation (SecAgg)~\cite{bonawitz2017practical}, polylogarithmic/one-shot extensions (SecAgg+~\cite{bell2020secaggplus}, LightSecAgg~\cite{so2022lightsecagg}), and multi-round amortized-setup schemes (Flamingo~\cite{ma2023flamingo}, MicroSecAgg~\cite{guo2024microsecagg}) still introduce interactive unmasking or decryptor communication rounds, peer state/share storage, and bit-width expansion from \texttt{int8} to \texttt{int16} or \texttt{int32}, doubling BLE payloads ($12{,}912 \to 25{,}824$~B) on constrained nodes.

Third, integrating masked aggregation with offline Ethereum signing over lossy BLE links creates two protocol tensions:
\begin{itemize}
\item \emph{Verification vs.\ Confidentiality:} Standard blockchain-FL systems~\cite{nguyen2021flblockchain,cai2025tbdata} commit $\mathrm{Keccak256}(w_i)$ on-chain so servers detect relay tampering before FedAvg. Once weights are masked ($w_i \mapsto \tilde{w}_i$), plaintext commitments cannot be verified without heavy on-device zero-knowledge proofs.
\item \emph{Nonce Desynchronization vs.\ Forced Unmasking:} Because clients have no IP connectivity in our BLE star deployment, they sign raw transactions offline~\cite{khor2021public}. Packet loss or mempool eviction desynchronizes the local nonce ($N_{\mathrm{tx}}$) from Ethereum state, blocking future rounds. Conversely, while legitimate pending-transaction deferrals (Condition~F4) give a malicious relay plausible cover to claim a dropout, defending Shamir-based SecAgg against relay withholding of a submitted upload requires double masking and active survivor-consistency rounds~\cite{bonawitz2017practical} that exceed BLE MCU budgets.
\end{itemize}

This letter addresses these trade-offs through \emph{Paired Epoch-Keyed \texttt{int8} Secure Aggregation} and three-stage server validation. We deliberately trade full $N$-client anonymity for 2-client pair-sum privacy: an even number of clients ($N=2P$) form disjoint pairs, reusing EIP-155 \texttt{secp256k1} keys (with domain separation) for one-time wallet-bound Elliptic Curve Diffie--Hellman (ECDH) setup. Using authenticated epochs and a stack-computed Keccak-256 counter-mode generator, each pair masks $[-64,63]$-clipped dense-head deltas modulo 256 so pair sums cancel bit-exactly in signed \texttt{int8} at identical 12,912-byte payloads and zero extra BLE round-trips. Client-signed EIP-155 transactions commit $(e_t, k, H(M_{\mathrm{global}}^R), \tilde{w}_i)$ for immediate off-chain Stage-1 verification and asynchronous on-chain auditability of submitted updates (retaining hashes of rejected pairs for provenance), while Stages~2 and~3 enforce dropout exclusion and norm filtering. Our contributions are:
\begin{enumerate}
\item \textbf{Authenticated Zero-Expansion \texttt{int8} Masking:} Wallet-bound ECDH pairing, HMAC-authenticated 72-byte global-model downlinks with bounded epoch advance, atomic NVMC Flash persistence of \texttt{last\_masked\_epoch}, and \texttt{int8} masking preserving 12,912-byte payloads at +204~B static SRAM and +2,024~B Flash in ARM Cortex-M4F ELF builds.
\item \textbf{Three-Stage Server Validation \& Nonce Recovery:} Stage-1 ECDSA commitment verification (including downlink digest binding), Stage-2 complete-pair gating without unmasking, Stage-3 calibrated $L_2$-norm filtering ($\tau_{\mathrm{pair}}=500$), and 72-byte HMAC nonce recovery ($N_{\mathrm{cand}} \in \{N_{\mathrm{tx}}, N_{\mathrm{tx}}+1\}$).
\item \textbf{Analysis \& Separated Symbolic Proofs:} Exact discrete-uniform dispersion ($\sigma \approx 33.1$), continuity bounds, and a 14-query ProVerif~2.05 model~\cite{blanchet2016proverif} separating external network guarantees (Q1, Q8--Q11) from colluding $(ER, CS)$ guarantees (Q2--Q7, Q12--Q14) in 0.40~s.
\item \textbf{Cross-Tier Evaluation:} ARM ELF measurements, live 4-client C++17 HTTP checks (V1--V7), 100 fault trials (F1--F8), calibrated norm separation across benign/poisoned regimes, Monte Carlo scaling, and trainable Non-IID ($\alpha \in \{0.5, 0.3, 0.1\}$) ablations.
\end{enumerate}

\section{Proposed Protocol and Analysis}
\label{sec:protocol}

\subsection{System and Threat Model}
\begin{figure*}[!t]
\centering
\includegraphics[width=0.95\textwidth]{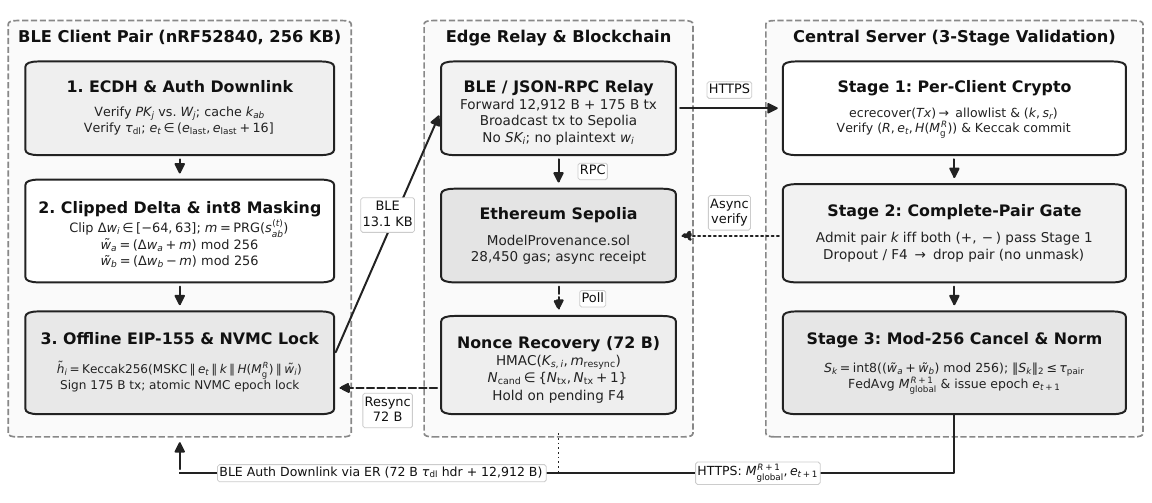}
\caption{Architecture of Paired Epoch-Keyed \texttt{int8} Secure Aggregation: wallet-bound ECDH setup, HMAC-authenticated global downlink ($72$~B header), streaming mod-256 masking, atomic NVMC lock + offline EIP-155 signing, autonomous HMAC nonce recovery, and three-stage validation.}
\label{fig:arch}
\end{figure*}

The system coordinates four entities (Fig.~\ref{fig:arch}): $N=2P$ BLE sensor clients arranged in disjoint pairs $k \in \{0,\dots,P-1\}$ as $(C_{2k}^{+}, C_{2k+1}^{-})$, an edge relay ($ER$), a central server ($CS$), and an Ethereum provenance contract ($BC$). Client $C_i$ stores its \texttt{secp256k1} private key $SK_i$ in on-chip NVMC Flash (software isolation; physical chip extraction is outside scope) and shares a 256-bit recovery/authentication key $K_{s,i}$ exclusively with $ER$~\cite{khor2021public}.

We assume an active Dolev--Yao attacker over BLE and IP channels plus an \emph{honest-but-curious, potentially colluding} $(ER, CS)$ pair attempting to infer individual deltas $\Delta w_i$ or forge client provenance. Active pair partners are assumed not to collude with $(ER, CS)$ against each other. For nonce recovery and downlink HMAC verification (Q1, Q8--Q11), $ER$ is assumed honest with uncompromised $K_{s,i}$, where safety against arbitrary nonce manipulation is bounded by Eq.~\eqref{eq:nonce_bound}; all individual-delta secrecy and commitment-binding properties (Q2--Q7, Q12--Q14) hold even if $ER$ colludes with $CS$ and discloses $K_{s,i}$.

\subsection{Wallet-Bound Pairing and Authenticated Epoch Masking}
\textbf{One-Time Wallet-Bound ECDH Setup:} At bootstrap, pair partners exchange 64-byte uncompressed \texttt{secp256k1} public keys $PK_j$. Before scalar multiplication, $C_i$ verifies that $PK_j=(x,y)$ is non-infinity, satisfies $y^2 \equiv x^3 + 7 \pmod p$, and matches partner $C_j$'s allowlisted Ethereum address $W_j$:
\begin{equation}
\mathrm{Keccak256}(PK_j)_{[12:32]} \stackrel{?}{=} W_j.
\end{equation}
This check prevents $ER$ from substituting an attacker key during pairing. Client $C_i$ derives and caches a single 32-byte pairwise base key once:
\begin{equation}
k_{ab} = \mathrm{Keccak256}\!\big(\texttt{"PAIR"} \parallel \mathrm{be}_{32}(\mathrm{ECDH}(SK_i, PK_j)_x)\big).
\end{equation}
Reusing $SK_i$ across EIP-155 signing and one-time ECDH avoids storing a second long-term secret in Flash; explicit domain separation (\texttt{"PAIR"} vs.\ RLP transaction preimages) isolates both uses, and separate keys can be substituted without protocol changes if deployment policy requires.

\textbf{Authenticated Downlink \& Bounded Epoch Anti-Reuse:} To block spoofed global models and epoch-exhaustion DoS under an active BLE Dolev--Yao attacker, $ER$ prepends an authenticated 72-byte header $[R \parallel e_t \parallel H(M_{\mathrm{global}}^R) \parallel \tau_{\mathrm{dl}}]$ to every 12,912-byte model downlink, where $\tau_{\mathrm{dl}} = \mathrm{HMAC}_{\mathrm{SHA-256}}(K_{s,i}, \texttt{"GLBL"} \parallel W_i \parallel \mathrm{le}_4(R) \parallel \mathrm{le}_4(e_t) \parallel H(M_{\mathrm{global}}^R))$. Client $C_i$ verifies $\tau_{\mathrm{dl}}$ in constant time and enforces a bounded monotonic epoch window:
\begin{equation}
e_{\mathrm{last}} < e_t \le e_{\mathrm{last}} + \Delta_{\max} \quad (\Delta_{\max}=16),
\end{equation}
before checking $\mathrm{Keccak256}(M_{\mathrm{global}}^R)$ and overwriting local weights. Firmware also verifies Eq.~(3) in \texttt{execute\_\allowbreak fl\_\allowbreak round\_\allowbreak in\_\allowbreak place} and persists \texttt{last\_\allowbreak masked\_\allowbreak epoch} ($e_{\mathrm{last}}$) atomically inside NVMC Flash alongside the pending-tx lock in a single 32-bit append slot (\texttt{NVMC\_\allowbreak HEADER\_\allowbreak WORDS=6}, 1,018 slots per 4~KB page) \emph{before} BLE uplink transmission, guaranteeing across reboots that a node never re-masks under a previously used epoch after recovery.

\textbf{Streaming PRG \& Zero-Copy Clipped Delta Masking:} Under authenticated $(R, e_t)$, both partners derive a 256-bit epoch seed:
\begin{equation}
s_{ab}^{(t)} = \mathrm{Keccak256}\!\big(\texttt{"EPCH"} \parallel k_{ab} \parallel \mathrm{le}_4(e_t) \parallel \mathrm{le}_2(k)\big),
\end{equation}
and stream 32-byte blocks $m_j = \mathrm{Keccak256}(s_{ab}^{(t)} \parallel \mathrm{le}_4(j))$ ($j=0,\dots,403$) using a 32-byte stack buffer, avoiding a 12.9~KB SRAM mask array. After $E=20$ local SGD steps on the dense classification head over frozen MobileNetV1-0.25 features~\cite{tinyfedtl2022}, $C_i$ holds float shadows while its byte buffer retains $M_{\mathrm{global}}^R$. Across weight coordinates $d \in [0, 12911]$ (keeping the 11-byte metadata trailer at zero delta), $C_i$ clips quantized deltas to $[-64, 63]$ and masks in place modulo 256:
\begin{equation}
\tilde{w}_{2k+r}[d] = \big(\Delta w_{2k+r}[d] + s_r \cdot m_{ab}^{(t)}[d]\big) \bmod 256,
\end{equation}
with $s_r = +1$ for $C_{2k}^{+}$ and $-1$ for $C_{2k+1}^{-}$.

\textbf{Digest-Bound On-Chain Commitment:} To detect downlink model equivocation as well as masked-weight tampering, $C_i$ binds the active global-model digest $H(M_{\mathrm{global}}^R)$ inside the masked commitment:
\begin{equation}
\tilde{h}_i = \mathrm{Keccak256}\!\big(\texttt{"MSKC"} \parallel \mathrm{le}_4(e_t) \parallel \mathrm{le}_2(k) \parallel H(M_{\mathrm{global}}^R) \parallel \tilde{w}_i\big),
\end{equation}
and signs an offline 175-byte EIP-155 legacy transaction calling \texttt{anchorModelUpdate}$(R, \tilde{h}_i)$, transmitting a 13,101-byte BLE wire frame (14~B header + 12,912~B $\tilde{w}_i$ + 175~B tx).

\subsection{Three-Stage Server Validation and Nonce Recovery}
$ER$ broadcasts signed transactions to Ethereum and relays $(\tilde{w}_i, Tx_{\mathrm{signed}}, e_t, k)$ via HTTPS to $CS$, which enforces three gates:
\begin{enumerate}
\item \textbf{Stage 1 (Per-Client Crypto Check):} $CS$ runs \texttt{ecrecover} on $Tx_{\mathrm{signed}}$ (enforcing EIP-2 low-$S$, \texttt{chain\_id}, and contract address), maps $W_i$ to allowlisted pair $(k, s_r)$, validates active $(R, e_t)$, 12,912-byte length, non-duplication, and recomputes Eq.~(6) against its active \texttt{keccak256}($M_{\mathrm{global}}^R$) under lock. Relay tampering, pair/epoch swapping, or downlink model equivocation fails immediately (HTTP 400/403/409).
\item \textbf{Stage 2 (Complete-Pair Gate):} Pair $k$ advances \emph{if and only if both} $C_{2k}^{+}$ and $C_{2k+1}^{-}$ pass Stage~1 under identical $(R, e_t)$. Dropouts or F4-deferred nodes cause both pair shares to be dropped (\texttt{PAIR\_DROPPED\_INCOMPLETE}) without unmasking.
\item \textbf{Stage 3 (Mod-256 Cancellation \& Norm Gate):} For each complete pair $k$, $CS$ cancels masks byte-wise to signed \texttt{int8}:
\begin{equation}
S_k[d] = \mathrm{int8}\big((\tilde{w}_{2k}^{+}[d] + \tilde{w}_{2k+1}^{-}[d]) \bmod 256\big).
\end{equation}
Pairs with $\|S_k\|_2 > \tau_{\mathrm{pair}}$ ($\tau_{\mathrm{pair}}=500$) are discarded (\texttt{PAIR\_REJECTED\_NORM}) while retaining both signed transaction hashes for auditability. Across admitted pairs $\mathcal{P}_{\mathrm{valid}}$, $CS$ updates FedAvg:
\begin{equation}
\scalebox{0.92}{$\displaystyle M_{\mathrm{global}}^{R+1} = \mathrm{clip}_{\mathrm{int8}}\!\left(\mathrm{rint}\!\left(M_{\mathrm{global}}^R + \frac{1}{2|\mathcal{P}_{\mathrm{valid}}|}\sum_{k \in \mathcal{P}_{\mathrm{valid}}} S_k\right)\right),$}
\end{equation}
advances $(R, e_t)$, and monitors Sepolia inclusion asynchronously.
\end{enumerate}

\textbf{Bounded Recovery \& Provenance--Cadence Boundaries:} Upon broadcast failure or mempool eviction ($N_{\mathrm{pending}} = N_{\mathrm{confirmed}}$), $ER$ sends a 72-byte HMAC recovery message $\{W_i, N_{\mathrm{cand}}, ctr, R, \tau\}$ computed with $K_{s,i}$, which $C_i$ accepts only if $\tau$ holds, $R$ matches, $ctr > ctr_{\mathrm{prev}}$, and:
\begin{equation}
\label{eq:nonce_bound}
N_{\mathrm{cand}} \in \{N_{\mathrm{tx}},\, N_{\mathrm{tx}} + 1\},
\end{equation}
persisting state into NVMC Flash. Three operational boundaries apply: (i)~to prevent chain-reorg nonce gaps above $N_{\mathrm{tx}}+1$, $ER$ should issue $N_{\mathrm{cand}} = N_{\mathrm{tx}} + 1$ only after finalized/multi-block confirmation rather than 1-block receipts; (ii)~legacy \texttt{gasPrice} must include sufficient headroom above baseline fee spikes (or trigger timed F4 drop escalation) so transactions do not stall indefinitely in the mempool; and (iii)~because $CS$ aggregates updates off-chain prior to mining, a transaction evicted post-aggregation leaves an unanchored discrepancy if $N_{\mathrm{tx}}$ is reused unless $CS$ directly rebroadcasts retained $Tx_{\mathrm{signed}}$ or gates aggregation on mempool/chain inclusion.

\subsection{Correctness, Dispersion, and Continuity Analysis}
\textbf{Bit-Exact Cancellation \& Dropout Safety:} Since $\Delta w_{2k}^{+}[d], \Delta w_{2k+1}^{-}[d] \in [-64, 63]$, their sum lies strictly inside $[-128, 126] \subset [-128, 127]$, avoiding 8-bit overflow wraparound while Stage~2 discards incomplete pairs without reconstructing shares so dropping $C_{2k+1}^{-}$ leaks nothing from $C_{2k}^{+}$.

\textbf{Exact Discrete-Uniform Dispersion:} When partners mask under mismatched epochs ($e_t \ne e_t'$, e.g., corrupt seed/epoch while committing matching Eq.~(6) metadata) or inject wraparound noise, uncancelled bytes behave as independent discrete uniform residues over $\{-128, \dots, 127\}$ ($\mu = -0.5$, $\sigma_{\mathrm{byte}}^2 = 5{,}461.25$, $\mathbb{E}[X^2] = 5{,}461.50$, $\mathbb{E}[X^4] = 53{,}692{,}552.5$). Across $D=12{,}912$ coordinates, the uncancelled $L_2$-norm has mean $\mathbb{E}[\|S_k\|_2] \approx \sqrt{D\,\mathbb{E}[X^2]} = 8{,}397.55$ and delta-method standard deviation $\sigma \approx \sqrt{\mathrm{Var}(X^2)/(4\,\mathbb{E}[X^2])} = 33.05$ (rather than a Gaussian $\sigma_{\mathrm{byte}}/\sqrt{2}$ approximation), providing $>230\sigma$ separation above $\tau_{\mathrm{pair}}=500$.

\textbf{Multi-Round Survival:} Under independent per-client transient faults $p_f$ and idealized recovery between rounds, pair completion follows $q=(1-p_f)^2$, yielding multi-pair FedAvg round survival:
\begin{equation}
P_{\mathrm{round}}(N, p_f) = 1 - \big(1 - (1-p_f)^2\big)^{N/2}.
\end{equation}

\section{Evaluation and Formal Verification}
\label{sec:eval}

We separate three evidence tiers for transparency: (i)~baseline single-node silicon measurements on Arduino Nano 33 BLE Sense (nRF52840, 64~MHz Cortex-M4F, 256~KB SRAM) using a Nordic PPK~II and OV7675 + TFLM MobileNetV1-0.25~\cite{tinyfedtl2022}; (ii)~direct ARM Cortex-M4F ELF section measurements via \texttt{arduino-cli} (\texttt{arduino:\allowbreak mbed\_nano:\allowbreak nano33ble}, \texttt{-DENABLE\_\allowbreak SYNTHETIC\_\allowbreak SMOKE\_TEST}); and (iii)~host C++17 interoperability, live 4-client HTTP tests, calibrated norm tests, Monte Carlo simulations, synthetic 5-seed ablations, and ProVerif~2.05 proofs.

\begin{table}[!t]
\centering
\caption{Client Overhead Comparison Across SecAgg Designs}
\label{tab:overhead}
\scriptsize
\setlength{\tabcolsep}{1.8pt}
\begin{tabularx}{\columnwidth}{@{}Lcccc@{}}
\toprule
\textbf{Scheme} & \textbf{Client SRAM} & \textbf{BLE Weight} & \textbf{Extra BLE} & \textbf{Colluding} \\
 & \textbf{SecAgg State} & \textbf{Payload} & \textbf{Rounds} & \textbf{$ER{+}CS$ Privacy} \\
\midrule
Plaintext FedAvg & 0 B & 12,912 B (\texttt{i8}) & 0 & None ($w_i$ exposed) \\
Bonawitz ($N\!=\!10$)~\cite{bonawitz2017practical} & $\approx 1.5$--3 KB & 25,824 B (\texttt{i16}) & 3--4 & $N$-client sum \\
Bonawitz ($N\!=\!100$)~\cite{bonawitz2017practical} & $\approx 15$--30 KB\textsuperscript{a} & 25,824 B (\texttt{i16}) & 3--4 & $N$-client sum \\
Flamingo / $\mu$SecAgg~\cite{ma2023flamingo,guo2024microsecagg} & $O(\log N)$--$O(N)$\textsuperscript{b} & $\ge 25.8$ KB (\texttt{i16/32}) & 1--2\textsuperscript{c} & $N$-client sum \\
\textbf{Paired \texttt{i8} (Ours)} & \textbf{+204 B} ($O(1)$)\textsuperscript{d} & \textbf{12,912 B (\texttt{i8})} & \textbf{0} & \textbf{2-client pair sum} \\
\bottomrule
\end{tabularx}
\par\vspace{3pt}{\raggedright\scriptsize
\textsuperscript{a}Linear $O(N)$ peer keys/Shamir shares; SecAgg+~\cite{bell2020secaggplus} achieves $O(\log N)$ graph state. \textsuperscript{b}Amortizes setup across rounds; still requires decryptor/peer committee shares. \textsuperscript{c}Interactive decryptor/unmasking rounds per aggregation step. \textsuperscript{d}ARM ELF verified (\texttt{fl\_node}: $64{,}920\!\to\!65{,}088$~B; \texttt{global\_rx\_hdr}: $36\!\to\!72$~B; \texttt{.text} $+2{,}024$~B).\par}
\end{table}

\textbf{Embedded Memory and Timing Overhead:} Table~\ref{tab:overhead} compares per-client overhead against single-round and multi-round SecAgg baselines. Verified ARM Cortex-M4F ELF compilation confirms that ECDH setup, 72-byte authenticated downlinks, atomic NVMC epoch tracking, and streaming \texttt{int8} masking add \textbf{+2,024~B Flash} ($335{,}248 \to 337{,}272$~B) and \textbf{+204~B static SRAM} ($+168$~B in \texttt{fl\_node} + $+36$~B in \texttt{global\_rx\_hdr}), remaining $O(1)$ in $N$ and fitting inside the 194.5~KB / 256~KB baseline ($>61$~KB headroom). On host C++17, streaming PRG masking plus \texttt{"MSKC"} hashing takes $1.26$~ms (one-time ECDH takes $25.67$~ms). Cycle-scaled to measured nRF52840 Keccak timings ($9.0$~ms per 12,912-byte hash = 95 permutations), the 406 net additional permutations project \textbf{+38.46~ms} ($\mathbf{0.59\%}$ of the $6{,}515$~ms / $739.72$~mJ baseline). Direct nRF52840 timing and peak stack measurement during ECDH/HMAC execution remain part of planned hardware-in-the-loop profiling. Total BLE uplink frame size is $13{,}101$~B ($14$~B header + $12{,}912$~B masked weights + $175$~B raw tx, vs.\ $13{,}095$~B / $13{,}087$~B baseline). Sepolia anchoring ($28{,}450$ gas; $14.1 \pm 3.2$~s confirmation) is off the \emph{intra-round} server aggregation path, though avoiding confirmation-induced F4 pair drops across consecutive rounds requires pacing rounds beyond $\approx 20\text{--}30$~s.

\begin{table}[!t]
\centering
\caption{Validation, Calibrated Norm Gate \& C++ Fault Suite}
\label{tab:validation}
\scriptsize
\setlength{\tabcolsep}{1.9pt}
\begin{tabularx}{\columnwidth}{@{}clLc@{}}
\toprule
\textbf{ID} & \textbf{Test / Attack Scenario} & \textbf{Enforcing Stage / Defense} & \textbf{Observed Result} \\
\midrule
V1 & Complete pairs ($N=4$, R1) & Stage 1--3 + 72~B Auth DL & $2/2$ pairs admitted \\
V2 & Single dropout / F4 hold & Stage 2 complete-pair gate & Incomplete pair dropped \\
V3 & Epoch desync ($e_1 \ne e_0$) & Stage 3 $\|S_k\|_2 \le 500$ & 20/20 det ($8{,}370$--$8{,}467$) \\
V4a & 10\% partial poison ($+63$) & Stage 3 $\|S_k\|_2 \le 500$ & 20/20 det ($\approx 2{,}264$) \\
V4b & Full $+63$ poison & Stage 3 $\|S_k\|_2 \le 500$ & 20/20 det ($\approx 7{,}159$) \\
V5 & Relay tamper / DL equivocation & Stage 1 \texttt{"MSKC"} w/ $H(M_{\mathrm{g}}^R)$ & Rejected (HTTP 400) \\
V6 & Spoofed wallet / dup / epoch & Stage 1 \texttt{ecrecover} checks & Rejected (403 / 409) \\
V7 & Auto relay + DL auth + reboot\textsuperscript{a} & 72~B HMAC + NVMC \texttt{epoch} lock & All checks passed \\
F1--F8 & 100 C++ recovery trials\textsuperscript{b} & HMAC + Eq.~\eqref{eq:nonce_bound} + NVMC & 100/100 pass ($22.8$~ms\textsuperscript{c}) \\
\bottomrule
\end{tabularx}
\par\vspace{3pt}{\raggedright\scriptsize
\textsuperscript{a}Host C++17/HTTP tests: NVMC reboot mask-reuse reject, bad DL HMAC reject, $e_t=2^{32}\!-\!1$ DoS reject, autonomous \texttt{poll\_and\_recover\_pending}. \textsuperscript{b}Trial mix: F1 RPC reject (15), F2 mempool eviction (15), F3 stale nonce (15), F4 pending hold (10), F5 payload tamper (15), F6 replay (10), F7 BLE loss (10), F8 reboot (10). \textsuperscript{c}Physical nRF52840 hardware median across 100 trials (65 recovered, 10 F4 deferred, 25 F5/F6 rejected in 1.1--4.2~ms).\par}
\end{table}

\begin{figure*}[!t]
\centering
\includegraphics[width=0.86\textwidth]{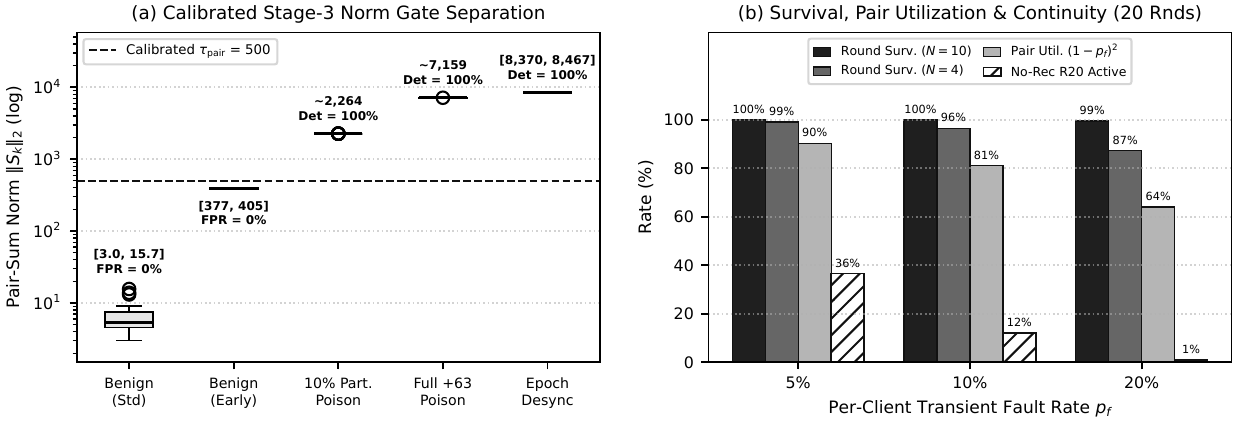}
\caption{(a)~Calibrated Stage-3 $L_2$-norm separation ($\tau_{\mathrm{pair}}=500$, 20 trials/class) across benign standard/early-round updates, 10\% partial $+63$ poison, full $+63$ poison, and epoch desync; (b)~20-round Monte Carlo empirical round survival ($N \in \{4,10\}$), single-pair utilization $(1-p_f)^2$, and non-recovery Round-20 active rate across $p_f \in \{5\%,10\%,20\%\}$ ($M=1{,}000$ runs).}
\label{fig:eval}
\end{figure*}

\textbf{Validation, Security Negative Checks, and Calibrated Norm Gate:} Table~\ref{tab:validation} separates live 4-client C++17 HTTP/security checks (V1--V7) from the 100 controlled F1--F8 fault trials (defining all 8 fault categories in footnote~\textsuperscript{b}). Beyond V1--V6, V7 verifies NVMC reboot persistence of \texttt{last\_masked\_epoch}, rejection of tampered 72-byte downlink HMACs, rejection of epoch-exhaustion increments ($e_t=2^{32}-1 > 16$), and Stage-1 rejection of downlink $H(M_{\mathrm{global}}^R)$ equivocation (HTTP~400). To calibrate $\tau_{\mathrm{pair}}=500$ across 20 trials/class (Fig.~\ref{fig:eval}(a)), we evaluate both standard dense-head pairs (\texttt{epochs=2}, \texttt{lr=0.01}: $\|S_k\|_2 \in [3.00, 15.65]$, mean $6.88$) and aggressive early-round updates from fresh weights (\texttt{epochs=20}, \texttt{lr=0.05}: $[377.06, 404.53]$, mean $392.54$), yielding 0\% false positives on both benign classes. Meanwhile, $\tau_{\mathrm{pair}}=500$ catches 20/20 trials of 10\% partial saturating poisoning ($[2{,}263.62, 2{,}263.67]$), full $+63$ poisoning ($[7{,}158.39, 7{,}159.05]$), and epoch desync ($[8{,}370.45, 8{,}466.60]$, closely matching theoretical $8{,}397.55 \pm 33.05$). Stealthy low-norm attacks crafted to remain below $\tau_{\mathrm{pair}}$ fall outside this threshold's detection boundary.

\textbf{Continuity Scaling and Trainable Non-IID Ablation:} In 20-round Monte Carlo runs ($M=1{,}000$, Fig.~\ref{fig:eval}(b)) assuming independent per-client faults and lossless recovery, non-recovery Round-20 client participation drops to $36.50\%$ ($p_f=5\%$), $12.03\%$ ($p_f=10\%$), and $0.93\%$ ($p_f=20\%$). With bounded recovery, all clients recover between rounds; empirical pair utilization matches $(1-p_f)^2$ ($90.28\%$, $81.02\%$, $63.98\%$), giving $M=1{,}000$ empirical Monte Carlo round survival of $99.11\%$ ($p_f=5\%$), $96.40\%$ ($p_f=10\%$), and $87.20\%$ ($p_f=20\%$) at $N=4$ (matching Eq.~(10) analytical values $99.05\%$, $96.39\%$, $87.04\%$), rising to $99.47\%$ empirical ($99.40\%$ analytical) at $N=10, p_f=20\%$.

Table~\ref{tab:ablation} evaluates $[-64,63]$ delta clipping and complete-pair gating across 5 random seeds ($42\text{--}46$, $R=20$ rounds) on a synthetic 256-d binary dense-head benchmark ($1{,}200$ samples split $960/240$ train/test, prototype $\sigma=0.22$, Gaussian noise $\sigma=0.85$, input scale $32.0$, $q_{\mathrm{scale}}=1/64$, \texttt{epochs=2}, \texttt{lr=0.01}, $40$-sample local batches; note that real-dataset accuracy on Visual Wake Words~\cite{chowdhery2019vww} / OV7675 hardware under Paired SecAgg remains future work). On IID and trainable Non-IID ($\alpha=0.5$) splits, fault-free clipped Paired \texttt{int8} SecAgg matches unclipped FedAvg bit-for-bit ($99.33\% \pm 0.61\%$ IID; $95.42\% \pm 4.86\%$ $\alpha=0.5$) and sustains $96.33\% \pm 3.93\%$ under $p_f=10\%$. At $\alpha=0.3$, Paired SecAgg maintains $79.25\% \pm 16.56\%$ vs.\ $75.08\% \pm 15.73\%$, whereas extreme skew ($\alpha=0.1, N=4$) collapses both unclipped FedAvg and SecAgg near binary chance ($51\text{--}54\%$) due to class imbalance rather than clipping.

\begin{table}[!t]
\centering
\caption{ProVerif 2.05 Verification Summary (14 Queries, 0.40~s)}
\label{tab:proverif}
\scriptsize
\setlength{\tabcolsep}{2.2pt}
\begin{tabularx}{\columnwidth}{@{}cLc@{}}
\toprule
\textbf{Query} & \textbf{Verified Symbolic Property (Separated Adversaries)} & \textbf{Result} \\
\midrule
\multicolumn{3}{@{}l}{\textit{Group A: External Dolev--Yao Adversary (Honest $ER$, Secret $K_{s,i}$)}} \\
Q1 & Non-disclosure of shared authentication/resync key $K_{s,i}$ & TRUE \\
Q8--Q10 & Injective recovery agreement, counter freshness, \& HMAC integrity & TRUE \\
Q11 & Downlink global-model header (\texttt{"GLBL"}) authenticity & TRUE \\
\midrule
\multicolumn{3}{@{}l}{\textit{Group B: Colluding $(ER, CS)$ + External DY (True even if $K_{s,i}$ disclosed)}} \\
Q2--Q3 & Non-disclosure of client signing keys $SK_a, SK_b$ & TRUE \\
Q4--Q5 & Secrecy of pairwise ECDH key $k_{ab}$ and epoch seed $s_{ab}^{(t)}$ & TRUE \\
Q6--Q7 & Secrecy of individual $\Delta w_a, \Delta w_b$ (w/ public \texttt{cancel\_pair}) & TRUE \\
Q12--Q13 & Commitment binding (\texttt{"MSKC"} w/ $H(M_{\mathrm{g}}^R)$) \& injective client auth & TRUE \\
Q14 & Complete-pair admission implies both signed matching $(R, e_t, k, H(M_{\mathrm{g}}^R))$ & TRUE \\
\bottomrule
\end{tabularx}
\end{table}

\begin{table}[!t]
\centering
\caption{Synthetic 256-d Clipping \& Dropout Ablation ($N=4$, 5 Seeds)}
\label{tab:ablation}
\scriptsize
\setlength{\tabcolsep}{2.6pt}
\begin{tabularx}{\columnwidth}{@{}lLcc@{}}
\toprule
\textbf{Partition} & \textbf{Configuration ($R=20$)} & \textbf{Mean Acc.} & \textbf{95\% CI} \\
\midrule
IID & Plaintext FedAvg (unclipped) & $99.33\%$ & $\pm 0.61\%$ \\
IID & Paired \texttt{int8} SecAgg ($p_f=0\%$) & $99.33\%$ & $\pm 0.61\%$ \\
IID & Paired \texttt{int8} SecAgg ($p_f=10\%$) & $99.50\%$ & $\pm 0.48\%$ \\
IID & Paired \texttt{int8} SecAgg ($p_f=20\%$) & $97.75\%$ & $\pm 2.30\%$ \\
Non-IID ($\alpha=0.5$) & Plaintext FedAvg (unclipped) & $95.42\%$ & $\pm 4.86\%$ \\
Non-IID ($\alpha=0.5$) & Paired \texttt{int8} SecAgg ($p_f=0\%$) & $95.42\%$ & $\pm 4.86\%$ \\
Non-IID ($\alpha=0.5$) & Paired \texttt{int8} SecAgg ($p_f=10\%$) & $96.33\%$ & $\pm 3.93\%$ \\
Non-IID ($\alpha=0.3$) & Plaintext FedAvg (unclipped) & $75.08\%$ & $\pm 15.73\%$ \\
Non-IID ($\alpha=0.3$) & Paired \texttt{int8} SecAgg ($p_f=10\%$) & $79.25\%$ & $\pm 16.56\%$ \\
Non-IID ($\alpha=0.1$) & Plaintext FedAvg (unclipped) & $51.08\%$ & $\pm 3.69\%$ \\
Non-IID ($\alpha=0.1$) & Paired \texttt{int8} SecAgg ($p_f=10\%$) & $54.33\%$ & $\pm 7.83\%$ \\
\bottomrule
\end{tabularx}
\end{table}

\textbf{Formal Verification \& Positioning:} We model the full protocol in ProVerif~2.05~\cite{blanchet2016proverif} with commutative ECDH, authenticated \texttt{"GLBL"} downlinks, digest-bound \texttt{"MSKC"} commitments, symbolic pair cancellation, and bounded nonce recovery. Under ideal primitives and uncompromised NVMC state (abstracting monotonic counters/epochs as fresh nonces without modeling cross-protocol ECDSA/ECDH algebraic interactions), all 14 queries (Q1--Q14) return \textbf{TRUE} in $0.40$~s (Table~\ref{tab:proverif}); an explicit stress check disclosing $(K_{s,a}, K_{s,b})$ confirms all 9 Group-B queries remain TRUE. Table~\ref{tab:sota} positions our work against 2024--2026 edge/MCU blockchain-FL frameworks.

\begin{table*}[!t]
\centering
\caption{Comparison Against Recent Edge and Microcontroller Blockchain-FL Frameworks (2024--2026)}
\label{tab:sota}
\scriptsize
\setlength{\tabcolsep}{2.6pt}
\begin{tabularx}{\textwidth}{@{}Lccclcc@{}}
\toprule
\textbf{Framework} & \textbf{Target Platform} & \textbf{Ledger Type} & \textbf{Offline Nonce Sync} & \textbf{Update Privacy vs.\ Colluding Server} & \textbf{MCU \texttt{i8} Mask} & \textbf{Formal Proof} \\
\midrule
Rimoli \textit{et al.}~\cite{rimoli2024bcca} & MCU / Gateway proxy & Hyperledger Fabric & Gateway-managed & Plaintext updates & No & None \\
TinyFLChain~\cite{tinyflchain2025} & Raspberry Pi (Linux) & Ethereum contracts & Direct RPC & Plaintext updates & No & None \\
TITAN-FedAnil+~\cite{hadi2026titan} & 8~GB Edge / GPU & Custom chain & Signed state jump & Robust AP clustering only & No & None \\
BeDaSH+~\cite{bedash2026access} & Cortex-M4 / Gateway & Hyperledger RAFT & Consortium gateway & ZK auth / GDPR Fabric commit & No & None \\
\textbf{Proposed Paired SecAgg} & \textbf{nRF52840 (256~KB)} & \textbf{Public EVM (Sepolia)} & \textbf{72~B HMAC Bounded} & \textbf{2-client pair sum (\texttt{i8} PRG)} & \textbf{Yes} & \textbf{ProVerif (14/14)} \\
\bottomrule
\end{tabularx}
\end{table*}

\section{Limitations and Conclusion}
\label{sec:conclusion}

Six deployment boundaries apply: (1)~disjoint pairs leak the 2-client sum $\Delta w_{2k}^{+} + \Delta w_{2k+1}^{-}$ to $CS$, requiring non-colluding pair partners; (2)~Stage-3 norm filtering catches epoch desync and $\ge 10\%$ saturating poisoning above $\tau_{\mathrm{pair}}=500$, not stealthy low-norm attacks or per-partner blame; (3)~\emph{permanent} offline failure of one node indefinitely strands its healthy partner until periodic or on-demand re-pairing occurs; (4)~caching static $k_{ab}$ from $SK_i$ offers no forward secrecy against later Flash extraction, while chain-reorg nonce gaps, legacy \texttt{gasPrice} headroom, and post-aggregation eviction discrepancies require confirmation-depth gating and CS rebroadcast; (5)~correlated BLE/RPC faults can lower empirical survival below independent Eq.~(10) estimates; and (6)~physical VWW~\cite{chowdhery2019vww}/OV7675 accuracy and direct nRF52840 ECDH/peak-stack profiling under Paired SecAgg remain future hardware work.

In conclusion, combining wallet-bound ECDH setup, 72-byte HMAC downlinks, atomic NVMC epoch-keyed \texttt{int8} masking, and three-stage validation provides 2-client pair-sum privacy alongside offline Ethereum auditability at +204~B static SRAM, zero extra BLE round-trips, and ProVerif-verified symbolic guarantees.

\section*{Declarations}
\footnotesize
\noindent\textbf{Funding:} Supported by the Ministry of Higher Education of Malaysia under the Fundamental Research Grant Scheme (FRGS/1/2023/ICT03/USMC/02/1).\\
\noindent\textbf{Conflict of Interest:} The authors declare no conflicts of interest.\\
\noindent\textbf{Data Availability:} Embedded C++, Python server/relay, ProVerif~2.05 models, and reproducibility tests are provided in the accompanying artifact repository.

{\sloppy\interlinepenalty=10000

}

\end{document}